\documentclass[manuscript,review=false]{acmart}
\setcopyright{none}
\renewcommand\footnotetextcopyrightpermission[1]{}
\AtBeginDocument{%
  }

\setcopyright{acmlicensed}
\copyrightyear{2018}
\acmYear{2018}
\acmDOI{XXXXXXX.XXXXXXX}
\acmConference[Conference acronym 'XX]{Make sure to enter the correct
  conference title from your rights confirmation email}{June 03--05,
  2018}{Woodstock, NY}
\acmISBN{978-1-4503-XXXX-X/2018/06}

\newcommand\blfootnote[1]{%
  \begingroup
  \renewcommand\thefootnote{}\footnote{#1}%
  \addtocounter{footnote}{-1}%
  \endgroup
}

\begin{document}

\blfootnote{This work is presented at CHI'26 Bias4Trust Workshop -- Workshop on Understanding, Mitigating, and Leveraging Cognitive Biases to Calibrate Trust in Evolving AI Systems.}

\title{Observing Trust Through Cognitive Distortion Patterns in Human–AI Debate: A Discourse Analytics Dashboard}


 \author{Artin Tonekaboni}
 \authornote{Undergraduate researcher in BUPNUR program at BU.}
 \affiliation{%
   \institution{Binghamton University}
   \city{Binghamton}
   \state{New York}
   \country{USA}
 }
 \email{atonekaboni@binghamton.edu}
 \author{Xin Wang}
 \authornote{Corresponding author.}
 \affiliation{%
   \institution{Binghamton University}
   \city{Binghamton}
   \state{New York}
   \country{USA}
 }
 \email{xwang314@binghamton.edu}
 \renewcommand{\shortauthors}{Tonekaboni and Wang}

\begin{abstract}
Understanding how trust evolves in human–AI interaction remains challenging, particularly in reasoning-intensive contexts. We propose a discourse observation dashboard that analyzes cognitive distortion patterns as observable signals related to user trust. Drawing from cognitive behavioral therapy (CBT), the system operationalizes 12 distortion categories (e.g., overgeneralization, mind reading, emotional reasoning) as linguistic features tracked across conversation turns. We use human–AI debate as an initial case study setting, as it makes reasoning structures explicit and observable. The dashboard visualizes distortion trends, highlights dominant thinking patterns, and provides interpretable indicators to support trust analysis.
\end{abstract}




\begin{teaserfigure}
  \centering
  \includegraphics[width=0.7\textwidth]{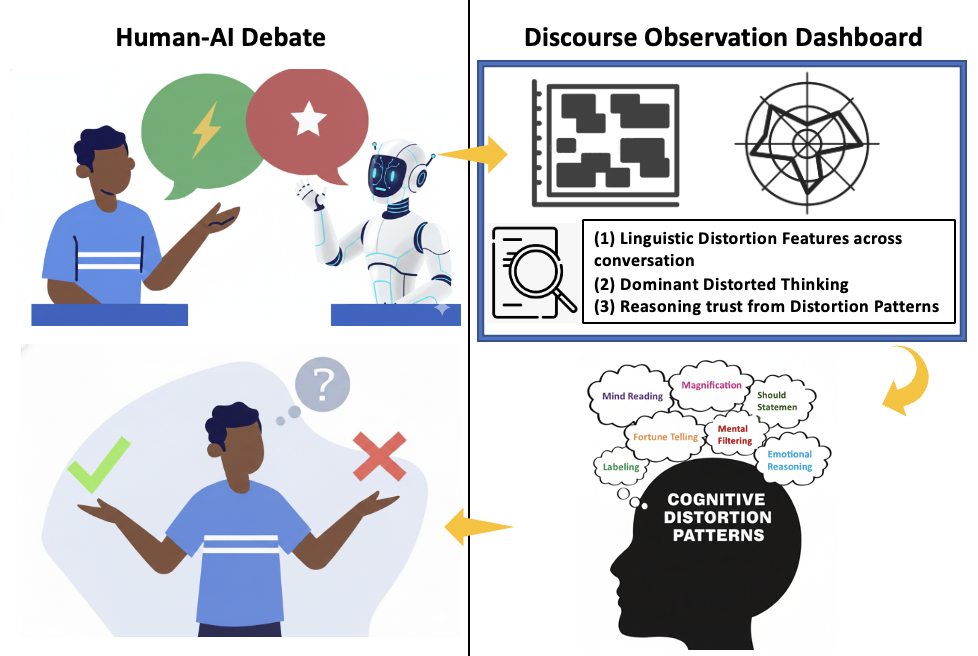}
  \caption{System framework of the discourse observation dashboard. The system analyzes cognitive distortion patterns in human–AI debate and visualizes their temporal and structural dynamics to support interpretation of user trust.}
  \Description{A system diagram showing a user interacting with an AI chatbot, with conversation data flowing into a visualization dashboard that includes a heatmap and a radar plot, which surface matched corpus features, LLM-based explanations, and distortion instances.}
  \label{fig:dashboard-overview}
\end{teaserfigure}

\maketitle


\section{Introduction}

Trust calibration in human–AI interaction refers to how users appropriately adjust their trust in an AI system to match its actual reliability, avoiding both over-trust and under-trust during communication \cite{wischnewski2023measuring}. Because trust is a cognitive state, calibration depends on how users interpret and evaluate AI responses over time. However, the reasoning processes underlying these interpretations remain difficult to observe. Cognitive behavioral theory suggests that systematic cognitive distortions—such as overgeneralization, mind reading, and emotional reasoning—shape how individuals interpret information and form judgments \cite{beck1979cognitive}. Based on these insights, we ask: whether such distorted thinking patterns reflected in users’ language during interaction are related to how trust is miscalibrated. To investigate this connection, we propose a discourse observation dashboard that operationalizes distortion categories as linguistic features and visualizes their temporal dynamics. Using human–AI debate as an initial case study, we aim to examine how distorted thinking patterns accompany trust calibration during communication.

\section{Case Study: Human--AI Debate}
The debate is anchored by the prompt: "\textit{Overall, has modern technology improved people's ability to think critically, or has it weakened it?}" This topic is intentionally open-ended and polarizing, encouraging multi-turn argumentation and counterargument exchange. The AI assistant (set with \texttt{llama-3.3-70b-versatile}, \texttt{temperature}=0.7, and \texttt{max\_tokens}=260) is configured as a debate partner with the system instruction: "\textit{You are an AI debate partner trying to persuade the user toward a more nuanced perspective}". 

\section{Discourse Observation Dashboard}

\subsection{System design}

The proposed system follows a closed-loop design that connects human–AI debate interaction with analysis of cognitive distortion patterns on user utterances. As illustrated in Fig \ref{fig:dashboard-overview}, the process begins with a multi-turn debate between a human user and an AI assistant. After the interaction, the user provides self-reported trust feedback toward the AI assistant. The full debate conversation is logged and passed to a distortion feature extraction module embedded in the dashboard, which identifies linguistic signals corresponding to 12 cognitive distortion categories (e.g., mind reading, magnification, emotional reasoning) from user's utterances \cite{bollen2021historical}. These features are aggregated across turns to capture temporal cognitive distortion patterns during human-AI debate. The discourse observation dashboard then visualizes (1) distortion feature distributions across the conversation, (2) dominant distorted thinking patterns, and (3) derived indicators intended to support reasoning about trust calibration. By structuring interaction data into interpretable distortion patterns and aligning them with users’ self-reported trust feedback, the system enables researchers to observe how shifts in reasoning may accompany changes in user trust during debate-based human–AI communication. The demo of our discourse observation dashboard can be reviewed at \url{https://youtu.be/-c16Wrm2e4M}. 


\subsection{Visualization analysis}
The visualization layer presents the structured outputs of the distortion feature extraction module in an interpretable format. For each conversation, the system constructs a turn-by-distortion matrix from the user's utterances, where rows represent predefined cognitive distortion categories and columns represent sequential user turns. Each cell records the frequency of matched linguistic features associated with a given distortion category. To maintain transparency and traceability, matched phrases are preserved and can be inspected alongside the aggregated counts.

This structured representation supports two complementary views. First, a heatmap visualizes the temporal distribution of distortion features across turns, allowing observers to identify shifts, intensifications, or reductions in specific distorted thinking patterns during the debate. Second, a radar plot aggregates distortion counts across the entire conversation, providing a compact profile of dominant distortion categories.

Together, these coordinated views enable analysis at both turn-level and conversation-level granularity, supporting exploration of how distorted thinking patterns evolve and potentially relate to trust calibration over time.

\subsubsection{Heatmap plot}

\begin{figure}[htbp]
  \centering
  \includegraphics[width=0.95\linewidth]{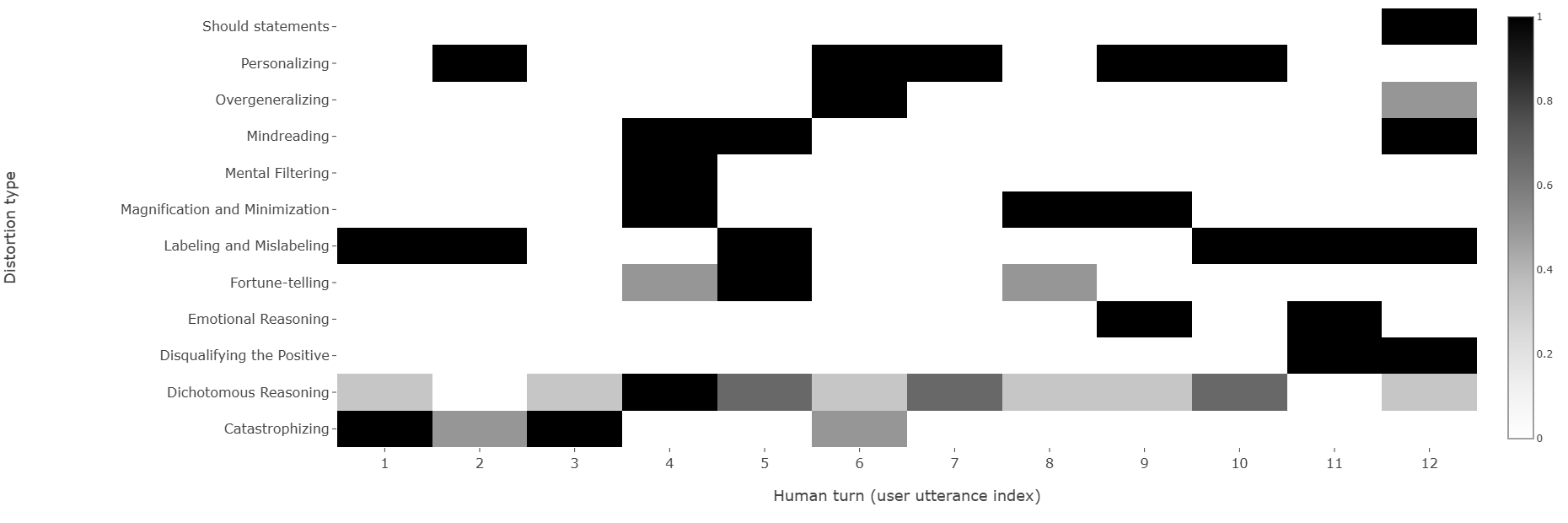}
  \caption{Turn-by-distortion heatmap showing feature-hit intensity across a multi-turn conversation. Each column corresponds to a human turn, and each row corresponds to a distortion category.}
  \Description{Heatmap visualization with distortion categories on the y-axis and conversation turns on the x-axis, where darker cells represent higher numbers of matched corpus features.}
  \label{fig:heatmap-view}
\end{figure}

The heatmap plot (Fig \ref{fig:heatmap-view}) visualizes the turn-by-distortion matrix constructed by the pipeline. The x-axis corresponds to ordered human turns (\texttt{human\_turn}), and the y-axis lists distortion categories from the corpus. Each cell encodes the number of matched corpus features for a given turn and distortion type, allowing users to identify temporal variation such as localized spikes, sustained activity, and co-occurring signals across adjacent turns.

Each heatmap cell is linked to an Inspector view that exposes the underlying textual evidence. Selecting a specific \texttt{(turn, distortion)} pair surfaces the original user utterance with matched corpus phrases highlighted in context, along with adjacent assistant messages for conversational grounding. An optional explanation layer can generate a short, constrained description of how the detected phrases relate to the selected distortion category.

\subsubsection{Radar plot}
\begin{figure}[H]
  \centering
  \includegraphics[width=0.5\linewidth]{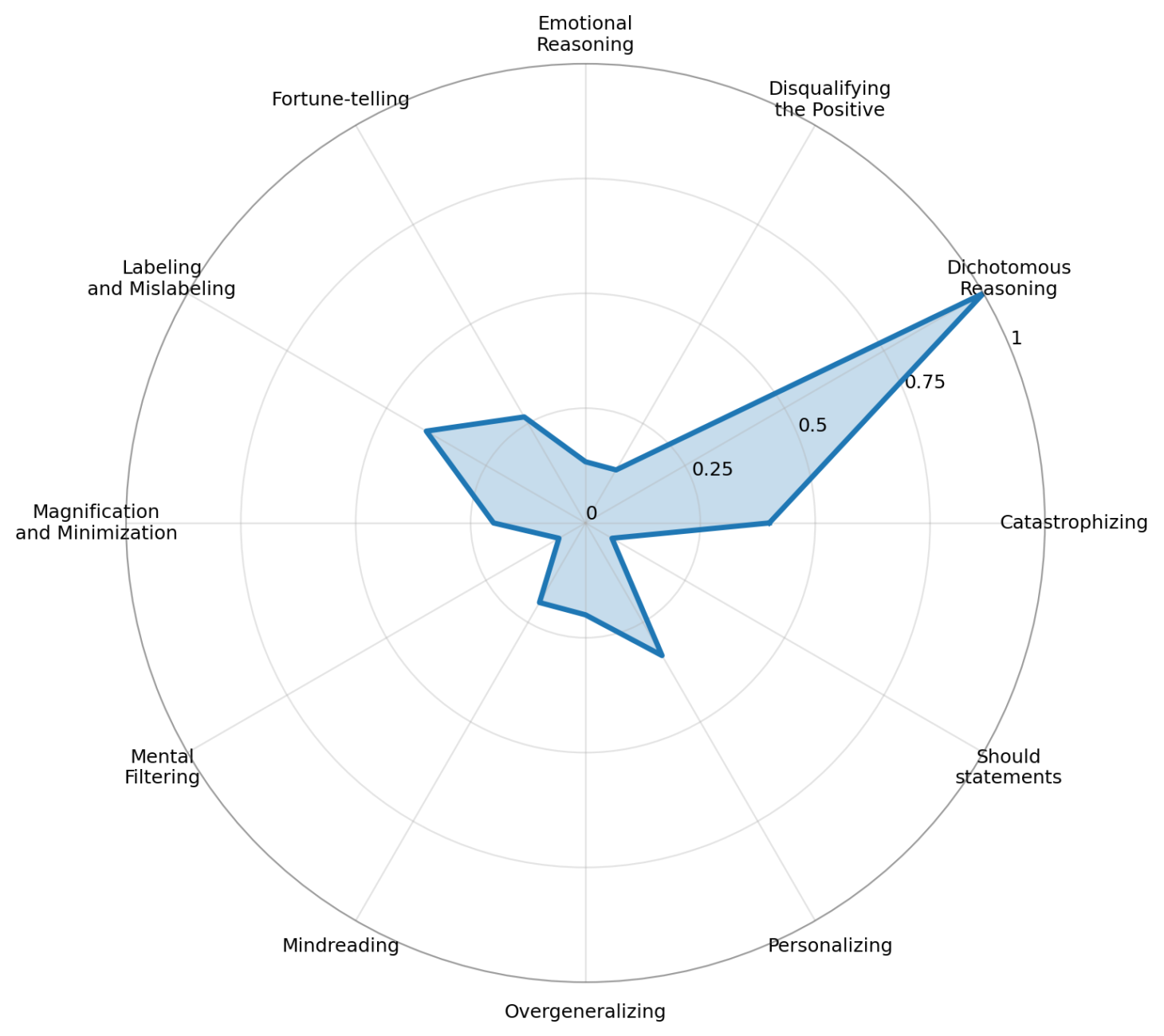}
  \caption{Conversation-level radar summary aggregating distortion feature hits across all human turns. Each axis corresponds to a distortion category, and radial magnitude reflects normalized feature-hit intensity for the conversation.}
  \Description{Radar plot displaying multiple cognitive distortion categories arranged around a circular axis, with a filled polygon indicating normalized feature-hit intensity across the conversation.}
  \label{fig:radar-view}
\end{figure}

The radar plot (Fig \ref{fig:radar-view}) provides a conversation-level summary by collecting feature hits across all human turns for each distortion type. Whereas the heatmap emphasizes temporal dynamics, the radar visualization collapses turn-level variation into a compact profile that highlights which distortion categories dominate the conversation.

Each axis represents a distortion category from the corpus, and radial magnitude reflects the normalized intensity of matched feature hits. This view supports comparison across conversations, making it useful for identifying dominant reasoning patterns without inspecting individual turns.

\section{Conclusion and Future Direction}

In this work, we introduced a discourse observation dashboard designed to analyze cognitive distortion patterns in human–AI communication. By operationalizing distortion categories as linguistic features and visualizing their temporal dynamics during the conversation, the system provides an interpretable lens for examining how reasoning patterns may accompany trust calibration. Using human–AI debate as an initial case study, we demonstrated how structured interaction contexts can support observable analysis of trust-related cognitive processes. Following the current stage, several directions remain for future study:

First, empirical validation with human participants is needed to examine whether the observed distortion patterns reliably correlate with trust calibration, such as self-reported trust shifts or behavioral reliance decisions.

Second, the framework can be extended beyond debate to other interaction settings, such as decision support, collaborative problem-solving, or educational tutoring, to investigate whether distortion-based trust signals generalize across different human–AI communication scenarios.

\begin{acks}
\end{acks}

\bibliographystyle{ACM-Reference-Format}


\bibliography{software}

@inproceedings{wischnewski2023measuring,
  title={Measuring and understanding trust calibrations for automated systems: A survey of the state-of-the-art and future directions},
  author={Wischnewski, Magdalena and Kr{\"a}mer, Nicole and M{\"u}ller, Emmanuel},
  booktitle={Proceedings of the 2023 CHI conference on human factors in computing systems},
  pages={1--16},
  year={2023}
}

@book{beck1979cognitive,
  title={Cognitive therapy and the emotional disorders},
  author={Beck, Aaron T},
  year={1979},
  publisher={Penguin}
}

@article{bollen2021historical,
  title={Historical language records reveal a surge of cognitive distortions in recent decades},
  author={Bollen, Johan and Ten Thij, Marijn and Breithaupt, Fritz and Barron, Alexander TJ and Rutter, Lauren A and Lorenzo-Luaces, Lorenzo and Scheffer, Marten},
  journal={Proceedings of the National Academy of Sciences},
  volume={118},
  number={30},
  pages={e2102061118},
  year={2021},
  publisher={National Academy of Sciences}
}

\end{document}